\documentclass[reprint,prb,aps,twocolumn,superscriptaddress,10pt]{revtex4-2}
\usepackage{amsmath}
\usepackage[english]{babel}
\usepackage{graphicx}
\usepackage{color}
\usepackage[rightcaption]{sidecap}

\sidecaptionvpos{figure}{t}
\usepackage{siunitx}
\usepackage[dvipsnames]{xcolor}

\usepackage[colorlinks,
            citecolor = blue, 
						linkcolor = blue,
						urlcolor  = blue,
						anchorcolor = blue,
						breaklinks = true
						]{hyperref}
						
\hypersetup{
    pdfstartpage=1,
    pdfstartview=Fit
}

\usepackage{cleveref}

\usepackage{soul}
\usepackage{ amssymb }
\newif\ifdraft
\drafttrue

\def \NIMSKW{Research Center for Electronic and Optical Materials, National Institute for Materials Science, 1-1 Namiki, Tsukuba 305-0044, Japan}

\def \NIMSTT{Research Center for Materials Nanoarchitectonics, National Institute for Materials Science,  1-1 Namiki, Tsukuba 305-0044, Japan\\$^\ddag$These authors contributed equally to this work}

\def \Basel{Department of Physics, University of Basel, Klingelbergstrasse 82, Basel CH-4056, Switzerland}
\def \Rochester{Department of Physics and Astronomy, University of Rochester, Rochester, New York 14627, USA}

\begin{document}


\title{Valley- and layer-coherent excitonic complexes in natural MoTe$_2$ bilayer}

\author{I. Krastilevskiy$^\ddag$}
\affiliation{\Basel}

\author{L. Wang$^\ddag$}
\affiliation{\Basel}

\author{J. James$^\ddag$}
\affiliation{\Basel}

\author{C. Joseph}
\affiliation{\Basel}

\author{X. Ma}
\affiliation{\Basel}

\author{J. Kim}
\affiliation{\Rochester}

\author{D.-V. Tuan}
\affiliation{\Rochester}

\author{K.~Watanabe}
\affiliation{\NIMSKW}

\author{T.~Taniguchi}
\affiliation{\NIMSTT}

\author{H. Dery}
\affiliation{\Rochester}

\author{T. Smole\'nski}
\email{tomasz.smolenski@unibas.ch}
\affiliation{\Basel}

\begin{abstract}
Collective excitations of multiflavor quantum systems are of central interest in modern condensed matter physics. Layered materials based on transition metal dichalcogenides provide a fertile platform for their exploration owing to the interplay between spin, valley, and layer degrees of freedom. Here, we exploit this setting to demonstrate novel multi-body optical excitations in a dual-gated natural MoTe$_2$ bilayer that uniquely exhibits a direct bandgap at the $K$ point of the Brillouin zone. Our low-temperature spectroscopy reveals a striking difference between the optical responses in the electron- and hole-doped regimes. While the latter closely resembles that of two individual monolayers, the former response exhibits distinct resonances when itinerant electrons populate both layers. We show that while these electrons retain a well-defined layer index, interlayer hybridization of the photoexcited electron enables the exciton to bind concurrently to two resident electrons in different layers, giving rise to valley- and layer-coherent hexciton resonances with no monolayer analogs. By tuning the displacement and magnetic fields, we control which layer and spin flavors participate in these complexes and show how a single optical excitation can correlate electrons in different layers, paving the way for engineering light-mediated many-body interactions.
\end{abstract}

\maketitle

\begin{figure*}[]
	\includegraphics[width=\textwidth]{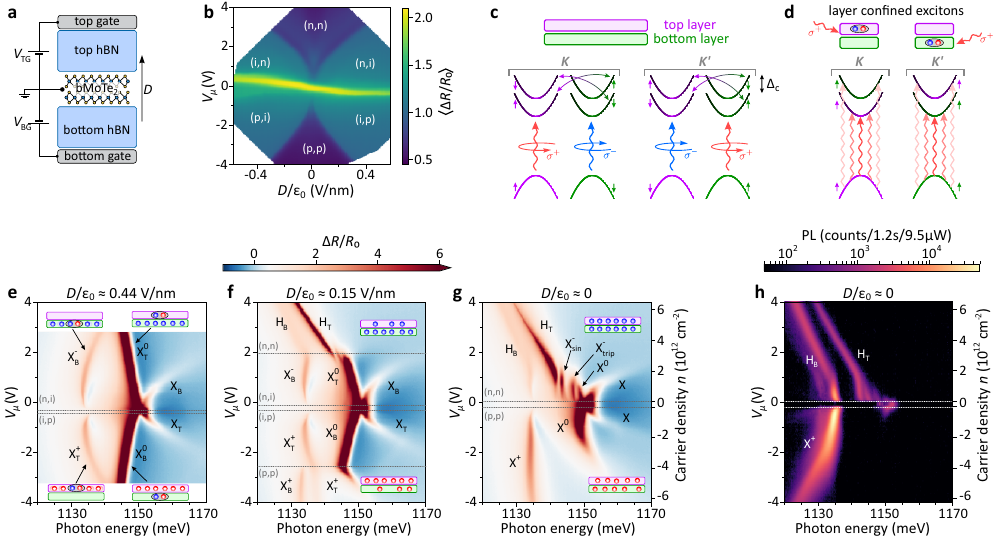}
    \caption{{\bf Optical response of natural MoTe$_2$ bilayer.}
	({\bf a}) Schematic of the dual-gated, hBN-encapsulated bMoTe$_2$ device used in this work.
	({\bf b}) Reflectance contrast $\langle\Delta R/R_0\rangle$ averaged over the measured spectral range as a function of $D/\epsilon_0$ and $V_\mu$. Labels $(\alpha,\beta)$ denote the doping of the bottom ($\alpha$) and top ($\beta$) layer: electron doping (n), hole doping (p) or intrinsic~(i).
	({\bf c}) Band schematics of bMoTe$_2$ at $K$ and $K'$ for $D=0$, with top- and bottom-layer bands in purple and green. Curved arrows: interlayer hybridization of the spin-orbit-split conduction bands at finite momenta; wavy arrows: $\sigma^\pm$-polarized optical transitions.
	({\bf d}) Layer-confined excitons formed from superpositions of transitions into both layer-hybridized conduction bands.
	({\bf e}--{\bf g}) $V_\mu$ dependence of $\Delta R/R_0$ spectra at $D/\epsilon_0\approx0.44$~V/nm ({\bf e}), $\approx0.15$~V/nm ({\bf f}) and $\approx0$ ({\bf g}). Dotted lines separate the doping regimes labeled as in ({\bf b}); insets sketch the carrier distribution between the layers.
	({\bf h}) Corresponding PL spectra at $D/\epsilon_0\approx0$ (logarithmic color scale; 980~nm excitation, 9.5~$\mu$W). All data were taken at $B=0$, at $T\approx1.6$~K (reflectance) and $T\approx3.2$~K (PL).
    \label{fig:fig1}}  
\end{figure*}

Understanding the nature of collective excitations arising from the interaction between bosonic impurities and a fermionic reservoir is a central problem in many-body physics~\cite{Chevy2006,Massignan2014,Massignan2026}. Following extensive investigations in ultracold atomic gases~\cite{Schirotzek2009,Kohstall2012,Koschorreck2012,Cetina2016,Hu2016,Jorgensen2016}, van der Waals (vdW) heterostructures based on atomically thin transition metal dichalcogenides (TMDs) have emerged as a versatile solid-state platform for investigating this problem. With their large carrier effective masses and reduced dielectric screening, layered TMDs support tightly bound excitons, which can act as optically active impurities coupled to itinerant electrons. Already in a single TMD monolayer, the interplay between spin and valley degrees of freedom gives rise to a variety of light-matter excitations. These range from trions formed by binding an exciton to a resident carrier~\cite{Mak2013,Ross2013,Courtade2017}, through Fermi polarons (or charged excitons) originating from collective excitations of trions correlated with Fermi-sea holes~\cite{Sidler2017,Efimkin2017,Fey2020,Glazov2020}, to hexcitons~\cite{VanTuan2022PRL,Li2022,Choi2024} and higher multivalley complexes~\cite{Dijkstra2025} arising from the simultaneous dressing of a single exciton by distinguishable Fermi seas in different valleys~\cite{VanTuan2022PRB}.

Qualitatively new avenues for exploring this frontier arise in bilayer TMD systems, where the additional layer degree of freedom enriches the spectrum of optical excitations. These excitations can be studied with unprecedented tunability in dual-gated device geometry, which enables independent control over the density and layer pseudospin of itinerant electrons~\cite{Shimazaki2020,Zhou2021,Schwartz2021,Kuhlenkamp2022,Liu2025}. However, despite their widespread use as probes of correlated electronic phases in twisted moir\'e systems~\cite{Regan2020,Xu2020,Cai2023,Zeng2023,Anderson2023,Li2026,MakShan2022}, the underlying nature of light-matter excitations in bilayer systems remains poorly understood. This is true even in translationally invariant 2H TMD bilayers, partly because these materials---unlike their monolayer counterparts---typically exhibit an indirect bandgap~\cite{Mak2010,Splendiani2010,Zhao2013}, which results in substantial spectral broadening and obscures the optical spectra.

In this work, we explore exciton dressing by a multiflavor carrier system in a charge-tunable natural MoTe$_2$ bilayer (bMoTe$_2$), which we show to uniquely host a direct bandgap at $K$ and $K'$ points of the Brillouin zone. Our low-temperature resonant spectroscopy reveals that the nature of bMoTe$_2$ optical transitions is drastically influenced by out-of-plane displacement field $D$: at large $D$, when resident carriers are layer-polarized, the optical spectra of electron- and hole-doped regimes are very similar, both governed primarily by collective excitations of intralayer trions. While this picture remains valid for the holes even when they reside in both layers around $D\approx0$, the optical response of an electron system in this regime changes qualitatively: even though the itinerant electrons themselves remain almost fully layer-polarized, sizable interlayer hybridization of a photoexcited electron at finite momentum enables the formation of thus-far-unexplored, layer- and valley-coherent excitonic complexes without monolayer counterparts. These findings constitute the first demonstration of hybrid, gate-tunable excitons binding concurrently to two electrons with distinct combinations of spin and layer indices, paving the way for exploring similar multiflavor optical excitations in correlated electronic phases hosted by moir\'e bilayer systems.

We study a dual-gated bMoTe$_2$ device (Fig.~\ref{fig:fig1}{\bf a}), enabling independent control over the chemical potential $V_\mathrm{\mu}=(V_\mathrm{BG}t_\mathrm{t} + V_\mathrm{TG}t_\mathrm{b})/2t_\mathrm{t}$ and the displacement field $D/\epsilon_0=\epsilon_\mathrm{hBN}(V_\mathrm{BG}/t_\mathrm{b} - V_\mathrm{TG}/t_\mathrm{t})/2$ by applying voltages $V_\mathrm{TG}$ and $V_\mathrm{BG}$ to the top and bottom gate electrodes, respectively; here, $\epsilon_\mathrm{hBN}$ is the dielectric constant of hexagonal boron nitride (hBN). The thicknesses $t_\mathrm{t}$ and $t_\mathrm{b}$ of the top and bottom hBN layers are selected to minimize the background reflection of the device, thereby amplifying the contrast of bMoTe$_2$ optical resonances (see Appendix Sec.~\ref{sec:fabrication} for details). The device is investigated by reflectance and photoluminescence (PL) spectroscopy at cryogenic temperatures (see Appendix Sec.~\ref{sec:experimental_setup} for details).

In the absence of a displacement field, the two MoTe$_2$ layers are energy-aligned, with their lowest-energy bands located at the $K$ and $K'$ points of the Brillouin zone. Due to inversion symmetry, the order of the spin-orbit-split bands---and hence the helicity of the optical transition between the bottommost conduction band and the topmost valence band---exhibits mirror symmetry between valleys in a given layer, and between layers in a given valley~\cite{Gong2013,Xu2014,Jones2014,Jiang2017}, as illustrated in Fig.~\ref{fig:fig1}{\bf c}. Application of $D>0$ ($D<0$) introduces a positive (negative) band offset between the top and bottom layers which, which together with the tunability of $V_\mu$, allows us to explore the full ambipolar charge diagram of the bMoTe$_2$ system (Fig.~\ref{fig:fig1}{\bf b}).

Figs.~\ref{fig:fig1}{\bf e-g} show representative $V_\mu$ evolutions of the reflectance contrast spectrum measured at various values of $D$. At large $D>0$, all electrons (holes) reside in the bottom (top) layer throughout the experimentally accessible range of $V_\mu>0$ ($V_\mu<0$), corresponding to densities reaching $\sim\pm6\times10^{12}\ \mathrm{cm}^{-2}$. In this \textit{layer-polarized} regime, the optical response is nearly identical in both cases (Fig.~\ref{fig:fig1}{\bf e}), reminiscent of the close similarity between the absorption spectra of electron- and hole-doped Mo-based monolayer systems~\cite{Smolenski2019,Liu2021}, including the MoTe$_2$ monolayer shown in Fig.~\ref{fig:methods_linewidth}. This indicates that the underlying physics in the \textit{layer-polarized} regime is determined primarily by intralayer interactions, which are responsible for the formation of negative or positive trions exhibiting similar binding energies due to the comparable effective masses of the two carrier species~\cite{Kormanyos2015,Yang2015}. Collective excitation of these trions dresses the exciton residing in the same layer as the itinerant carriers (bottom for electrons, top for holes) into an attractive polaron or, equivalently, a charged exciton: X$_\mathrm{B}^-$ or X$_\mathrm{T}^+$ for electron or hole doping, respectively. Concurrently, the exciton resonance (X$_\mathrm{B}$ or X$_\mathrm{T}$) in the same layer blueshifts and rapidly loses oscillator strength (transforming into a repulsive polaron). On the other hand, the exciton residing in the layer devoid of itinerant charges (X$^0_\mathrm{T}$ or X$^0_\mathrm{B}$) remains essentially undressed, thereby retaining its spectral weight. Coulomb interactions with carriers in the opposite layer nevertheless induce a redshift of X$^0_\mathrm{T}$ and X$^0_\mathrm{B}$ that is approximately proportional to the carrier density~\cite{Dery2025PRX}.

Upon reducing the displacement field, it becomes possible to introduce carriers into both layers at sufficiently large $|V_\mu|$ (Fig.~\ref{fig:fig1}{\bf f}). On the hole-doped side, the resulting changes in the reflectance spectra can still be understood in terms of intralayer physics: as soon as the bottom layer becomes doped, holes can form trions with the initially undressed X$^0_\mathrm{B}$ exciton, giving rise to a second resonance X$_\mathrm{B}^+$. By contrast, the optical response of the electron system evolves differently, resulting in an emergence of two new, redshifting resonances H$_\mathrm{B}$ and H$_\mathrm{T}$. This is even more pronounced in the \textit{layer-unpolarized} regime at $D\approx0$, where these two resonances dominate the electron-side spectra already at densities exceeding $\sim1\times10^{12}\ \mathrm{cm}^{-2}$ (Fig.~\ref{fig:fig1}{\bf g}).

This striking change in the spectral signatures of the electron system between the layer-polarized and layer-unpolarized regimes cannot be attributed to the occupation of valleys other than $K$ and $K'$. In that scenario, bMoTe$_2$ would exhibit an indirect bandgap, which would not only be inconsistent with previous studies~\cite{Lezama2015,Robert2016,Froehlicher2016,Helmrich2018}, but would also entail sizable broadening of the resonant optical transitions in the $K$-valley. Instead, we find that these transitions remain comparably narrow to their MoTe$_2$ monolayer counterparts (see Appendix Sec.~\ref{sec:mono_bi_cmp} for details). Moreover, the $V_\mu$-dependent reflectance and PL spectra exhibit the same low-energy resonances (see Fig.~\ref{fig:fig1}{\bf h})---including the two H$_\mathrm{B}$ and H$_\mathrm{T}$ features on the electron-doped side near $D=0$---providing further evidence that the underlying excitonic features originate exclusively from exciton-carrier interactions within the $K$ and $K'$ valleys.

In the following, we demonstrate that the investigated optical response originates from interlayer hybridization of the electron wavefunctions. Although such hybridization is forbidden by symmetry exactly at the $K$ point~\cite{Gong2013}, it becomes allowed at finite momenta $q=|{\bf k}-{\bf K }|\neq0$, resulting in mixing between the spin-orbit-split conduction bands of the bottom ($C_\mathrm{B}$) and top ($C_\mathrm{T}$) layers within a given valley, as sketched in Fig.~\ref{fig:fig1}{\bf c}. At momenta $q\sim1/a_\mathrm{B}$, set by the inverse exciton Bohr radius, the interlayer coupling substantially exceeds the relatively small conduction-band spin-orbit splitting $\Delta_\mathrm{c}$~\cite{Kim2026theory}. Consequently, both $C_\mathrm{B}$ and $C_\mathrm{T}$ bands contribute to exciton formation---in clear contrast to a TMD monolayer. Although analogous interlayer coupling is expected to be stronger for holes~\cite{Gong2013,Jones2014,Leisgang2020}, the spin-orbit splitting of the valence band ($V$) is substantially larger~\cite{Liu2013,Kormanyos2015,Jindal2025}, markedly suppressing the resulting wavefunction hybridization and leaving the hole layer index approximately well defined.

Importantly, this band hybridization does not imply that electrons comprising optically active excitons in bMoTe$_2$ must be delocalized across the layers. In the absence of itinerant carriers, the low-energy X$^0$ resonances correspond to layer-confined configurations formed from superpositions of $V\rightarrow C_\mathrm{B}$ and $V\rightarrow C_\mathrm{T}$ excitations. These superpositions preserve the intralayer character of the bound electron-hole pair (see Fig.~\ref{fig:fig1}{\bf d}), thereby maximizing its binding energy. This intralayer character is retained in the presence of itinerant holes: owing to their negligible interlayer hybridization, efficient trion formation is only possible between a hole and an exciton residing in the same layer. The situation is, however, different when both layers of bMoTe$_2$ are doped with itinerant electrons. Although these electrons remain layer-confined owing to the weak interlayer coupling at the investigated Fermi wavevectors, the photoexcited electron can delocalize across the layers, thus enabling the formation of intervalley excitonic complexes H$_\mathrm{B}$ and~H$_\mathrm{T}$.

\begin{figure}[]
	\includegraphics[width=\columnwidth]{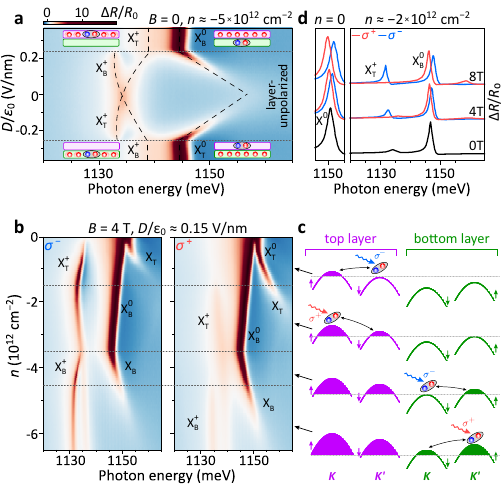}
		\caption{{\bf Layer-confined charged excitons in the hole-doped bMoTe$_2$.}
	({\bf a}) $D$ evolution of $\Delta R/R_0$ at $n\approx-5\times10^{12}$~cm$^{-2}$ and $B=0$. Dashed lines trace X$^+_\mathrm{B}$ and X$^+_\mathrm{T}$, and the corresponding X$_\mathrm{B}$ and X$_\mathrm{T}$; dotted lines at $|D|=D_\mathrm{c}$ bound the layer-unpolarized regime.
	({\bf b}) Hole-density dependence of $\Delta R/R_0$ in $\sigma^-$ (left) and $\sigma^+$ (right) detection at $B=4$~T and $D/\epsilon_0\approx0.15$~V/nm. Dotted lines mark the onset of filling of successive spin-valley-split valence bands.
	({\bf c}) Corresponding filling sequence of the top-layer (purple) and bottom-layer (green) valence bands, with the polarization-selective X$^+$ resonance that emerges at each filling step.
	({\bf d}) $\Delta R/R_0$ spectra at $n=0$ (left) and $n\approx-2\times10^{12}$~cm$^{-2}$ (right) for $D/\epsilon_0\approx0.15$~V/nm as well s $B=0$, 4, and 8~T in $\sigma^-$ (blue) and $\sigma^+$ (red), offset for clarity. All data were taken at $T\approx1.6$~K.
    \label{fig:fig2}}
\end{figure}

Before discussing their exact nature, we first provide additional evidence for the lack of interlayer hole hybridization. To this end, we examine the $D$-dependence of the reflectance spectrum at a relatively large hole density (Fig.~\ref{fig:fig2}{\bf a}). When the holes start to occupy both layers as $|D|/\epsilon_0$ is lowered below $D_\mathrm{c}/\epsilon_0\sim0.2\ \mathrm{V/nm}$, the excitons in each layer form intralayer trions, giving rise to the concurrent appearance of both X$^+_\mathrm{B}$ and X$^+_\mathrm{T}$ resonances. Crucially, these resonances evolve continuously as the holes are transferred from the bottom to the top layer upon increasing $D$, with the oscillator strength progressively shifting from X$^+_\mathrm{B}$ to X$^+_\mathrm{T}$ until X$^+_\mathrm{B}$ disappears completely at $D=D_\mathrm{c}$. The same continuous evolution is evident in the energies of both resonances, which cross around $D\approx0$, confirming their negligible hybridization.

This conclusion is further supported by our circular-polarization-resolved measurements of the evolution of $\Delta R/R_0$ with hole density $n$, carried out in an out-of-plane magnetic field $B=4$~T at finite $D/\epsilon_0\approx0.15$~V/nm (Fig.~\ref{fig:fig2}{\bf b}). Under these conditions, both layer and valley degeneracies are lifted, such that the injected holes sequentially fill the two valleys in the top layer---first $K$ and then $K'$---followed by the two valleys in the bottom layer in the reverse order---first $K'$ and then $K$---as schematically illustrated in Fig.~\ref{fig:fig2}{\bf c}. Given the singlet nature of intervalley trions~\cite{Back2017,WangZ2017,Smolenski2021}, this manifests in the sequential appearance of X$^+_\mathrm{B,T}$ resonances in the two circular polarizations upon increasing $|n|$, with both initially emerging exclusively in $\sigma^-$ helicity in the spin-polarized regime. This behavior is in clear contrast to that of the X$^0_\mathrm{B}$ resonance at low hole density, which remains similarly intense in both circular polarizations even when all the holes in the top layer are fully spin-valley polarized. In addition, X$^0_\mathrm{B}$ exhibits nearly the same Zeeman splitting as the exciton resonance at charge neutrality (Fig.~\ref{fig:fig2}{\bf d}) with the corresponding spectral $g$-factor of around $-4$, as expected for intralayer excitons in Mo-based monolayers~\cite{Arora2016,Koperski2019}. These findings demonstrate the absence of appreciable interlayer hole trion formation, further confirming the layer localization of the hole wavefunctions in the investigated bilayer system.

\begin{figure*}[]
	\includegraphics[width=\textwidth]{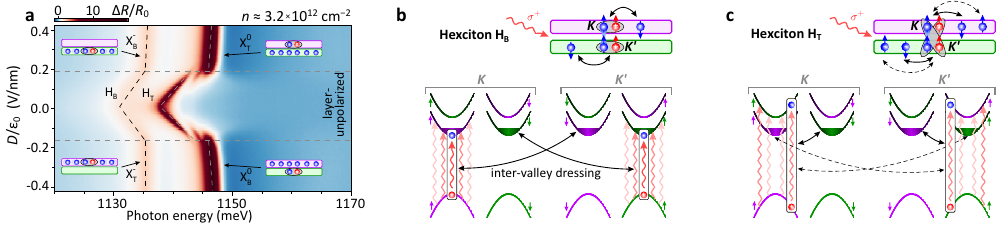}
	\caption{{\bf Valley- and layer-hybridized hexcitons in electron-doped bMoTe$_2$.}
	({\bf a}) Evolution of $\Delta R/R_0$ spectra with the displacement field $D$ at $n\approx3.2\times10^{12}$~cm$^{-2}$, $B=0$, and $T\approx1.6$~K. In the layer-unpolarized regime at low $|D|$ (between horizontal dashed lines), H$_\mathrm{B}$ and H$_\mathrm{T}$ evolve symmetrically about $D=0$. Once $|D|/\epsilon_0$ exceeds $\sim{0.2}~\mathrm{V/nm}$, the system enters the layer-polarized regime, where H$_\mathrm{T}$ disappears and H$_\mathrm{B}$ evolves into the intralayer X$^-_\mathrm{B,T}$ resonances. ({\bf b},{\bf c}) Real-space (top) and band (bottom) schematics of the hexcitons H$_\mathrm{B}$ (\textbf{b}) and H$_\mathrm{T}$ (\textbf{c}) under $\sigma^+$ excitation; shaded regions mark the electron Fermi seas. In H$_\mathrm{B}$, an exciton in the lower spin-orbit-split conduction band binds to two resident electrons, one in each layer, with spin opposite to that of the photoexcited electron. In H$_\mathrm{T}$, the photoexcited electron occupies the upper, layer-hybridized conduction band and can in principle be dressed by electrons from all four Fermi seas (both valleys and both layers). However, simultaneous binding to a second pair of electrons, with spin opposite to that of the first pair (dashed arrows), is suppressed, such that a single H$_\mathrm{T}$ complex predominantly binds only two resident electrons of the same spin, one in each layer.
    \label{fig:fig3}}
\end{figure*}

The qualitative change in the nature of the optical resonances on the electron side is further corroborated by Fig.~\ref{fig:fig3}{\bf a}, which shows the $D$-evolution of the reflectance spectrum at a relatively large electron density without magnetic field. Strikingly, both H$_\mathrm{B}$ and H$_\mathrm{T}$ resonances---that are visible in the layer-unpolarized regime at low $|D|$---exhibit markedly different behavior from their intralayer X$^+_\mathrm{B,T}$ counterparts in the hole-doped regime shown in Fig.~\ref{fig:fig2}{\bf a}. While the spectral positions of the latter are determined almost exclusively by the hole density in the corresponding layer---$n_\mathrm{B}$ for X$^+_\mathrm{B}$ and $n_\mathrm{T}$ for X$^+_\mathrm{T}$---the energy shifts of both H$_\mathrm{B}$ and H$_\mathrm{T}$ are governed by the electron density in the \textit{less populated layer}, $n_\mathrm{min}=\min(n_\mathrm{B},n_\mathrm{T})$, resulting in a symmetric evolution of the H$_\mathrm{B}$ and H$_\mathrm{T}$ transitions about $D=0$. Along with a substantial change in the doping-induced energy shift upon entering the layer-unpolarized regime with $n_\mathrm{min}\neq0$ (cf. Figs.~\ref{fig:fig1}{\bf f} and \ref{fig:fig3}{\bf a}), this directly confirms that H$_\mathrm{B}$ and H$_\mathrm{T}$ arise from concurrent dressing of optical excitations by the electrons residing in both layers. This is possible owing to the aforementioned interlayer hybridization of the high-momentum electron wavefunctions, which allows for the electron comprising a photogenerated exciton to spread across the two layers. In the presence of itinerant electrons in both of them, such an electron can simultaneously overlap with an electron in each layer. For a given $\sigma^+$ ($\sigma^-$) light polarization, such a complex can be excited in both $K$ and $K'$ valleys, with the photoexcited hole residing in top and bottom (bottom and top) layers. Superposition of these excitations thus ensures that not only the electrons, but also the hole is layer-delocalized, thereby maximizing their spatial overlap, and finally giving rise to the formation of tightly-bound interlayer and intervalley-coherent multi-body excitonic complexes, as illustrated in Fig.~\ref{fig:fig3}{\bf b,c}. 

As optical transitions are allowed between the valence band and both layer-hybridized spin-orbit-split conduction bands, there are two such complexes, H$_\mathrm{B}$ and H$_\mathrm{T}$. The former, lower-energy one originates from an exciton generated in the bottommost conduction band $C_\mathrm{B}$ (Fig.~\ref{fig:fig3}{\bf b}). Given that this band is also occupied by itinerant electrons, only intervalley singlet trions can form. As a consequence, H$_\mathrm{B}$ is a layer-coherent exciton that concurrently binds to two itinerant electrons, one in each layer, both with spin opposite to that of the layer-hybridized photogenerated electron (cf. Fig.~\ref{fig:fig3}{\bf b}). This demonstrates that H$_\mathrm{B}$ is a hexciton---a six-body complex formed by the photoexcited electron-hole pair and two resident electrons, each together with the hole it leaves behind in the Fermi sea~\cite{VanTuan2022PRL}.
In monolayers, such complexes have so far been observed only for excitons whose electron resides in the upper spin-orbit-split conduction band, which remains unoccupied by resident electrons: the A exciton in W-based monolayers~\cite{VanTuan2022PRL,Li2022} and the B exciton in MoSe$_2$~\cite{Choi2024}. Despite consisting of the same number of particles, H$_\mathrm{B}$ in bMoTe$_2$ is thus qualitatively different, as the involved resident electrons are of the same spin, but different layer index. 

The second, higher-energy excitonic complex H$_\mathrm{T}$ arises from a superposition of optically allowed $V\rightarrow C_\mathrm{T}$ transitions involving the topmost conduction band $C_\mathrm{T}$ at momenta $q$ away from the $K$ points. As in W-based monolayers, such an exciton can form a hexciton with two electrons residing in opposite valleys. In the case of bMoTe$_2$, however, H$_\mathrm{T}$ is a layer-coherent excitation of such hexcitons: a photon creates an electron-hole pair in a coherent superposition of $V\rightarrow C_\mathrm{T}$ transitions in the two layers, with the electron occupying the layer-hybridized $C_\mathrm{T}$ band. In principle, the pair can then be dressed by electrons from both valleys and both layers, as sketched in Fig.~\ref{fig:fig3}{\bf c}, giving rise to a ten-body excitonic complex. As we discuss below, simultaneous binding to a second pair of electrons is, however, suppressed, such that a single H$_\mathrm{T}$ complex predominantly involves only two resident electrons of the same spin, one in each layer. Throughout the text, we therefore refer to H$_\mathrm{T}$, like H$_\mathrm{B}$, as a six-body hexciton. 

The H$_\mathrm{T}$ transition is unaffected by phase-space filling, as proven by almost identical energies of H$_\mathrm{T}$ resonances in reflectance and PL spectra, independently of $n$ (see Fig.~\ref{fig:methods_rc_pl}). The energy redshift of H$_\mathrm{T}$ resonance when increasing the $n$ can be understood from the competition between two screening-induced mechanisms: the shrinkage in the semiconductor energy band-gap is faster than the rate at which the binding energy is weakened~\cite{Dery2025PRX}. The most prominent redshift of H$_\mathrm{T}$ appears around $D \approx 0$ (cf. Fig.~\ref{fig:fig1}{\bf g}), where the photoexcited pair can be evenly distributed in both layers, enabling its unbiased binding to electrons in both layers. The symmetric energy shifts of both H$_\mathrm{B}$ and H$_\mathrm{T}$ with $D$ in Fig.~\ref{fig:fig3}{\bf a} suggest that the spatial extent of the optically created electron-hole pair is governed by $D$-dependent distribution of resident electrons in the two layers. This conjecture is also supported by the smooth transitioning of H$_\mathrm{B}$ into the valley-selective intralayer X$^-_\mathrm{B,T}$ at high $|D|$, as well as the disappearance of H$_\mathrm{T}$ a few meV below the intralayer exciton resonance (X$^0_\mathrm{B,T}$). A unique behavior that emerges in bMoTe$_2$ is that the energy shifts of H$_\mathrm{B}$ and H$_\mathrm{T}$ are almost the same (cf. Fig.~\ref{fig:fig1}{\bf g} and Supplemental Material~\cite{SM}), despite the fact that the photoexcited electron in H$_\mathrm{B}$ shares the same spin, valley, and energy band with some of the resident electrons. Further study is required to understand why the phase-space filling in this bilayer system has a weaker signature on the energy shift when the photoexcited electron is indistinguishable from some of the resident electrons (e.g., compared with a WSe$_2$ monolayer where the resonance energy shift in such a case is evidently different than that of a complex with a distinguishable electron-hole pair~\cite{Dery2025PRX}).



\begin{figure*}[]
	\includegraphics[width=\textwidth]{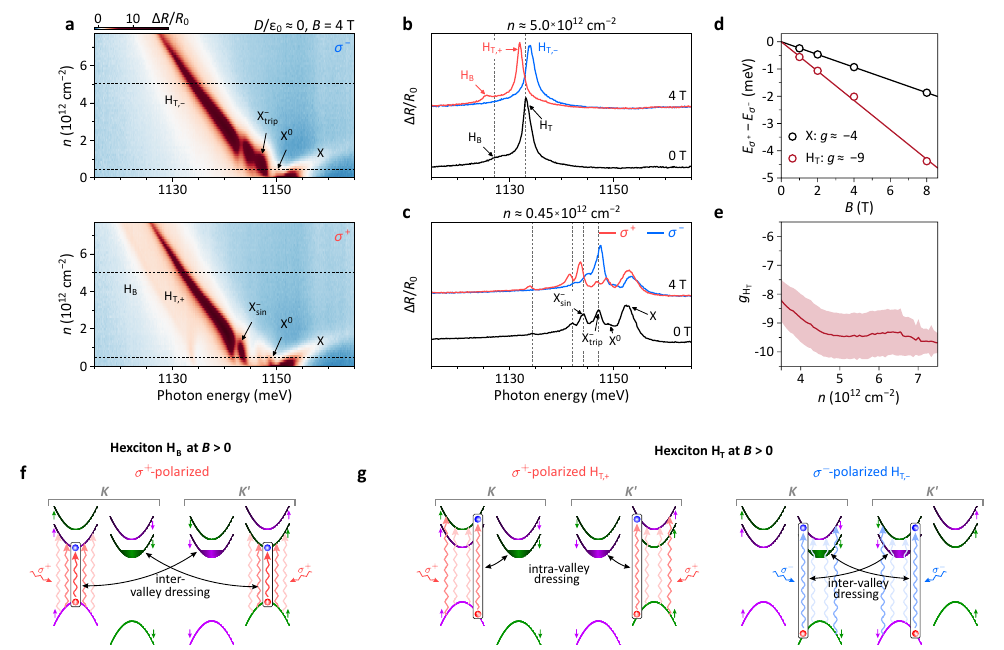}
	\caption{{\bf Multi-body excitonic complexes in a magnetic field.}
    ({\bf a}) Electron-density dependence of $\Delta R/R_0$ at $B=4$~T, $D/\epsilon_0\approx0$ and $T\approx3.2$~K in $\sigma^-$ (top) and $\sigma^+$ (bottom) detection. Horizontal dashed lines mark the densities of the spectra in \textbf{b} and \textbf{c}. ({\bf b},{\bf c}) $\Delta R/R_0$ spectra at $n\approx5.0\times10^{12}$~cm$^{-2}$ (\textbf{b}) and $0.45\times10^{12}$~cm$^{-2}$ (\textbf{c}), measured at $B=4$~T in $\sigma^+$ (red) and $\sigma^-$ (blue), with zero-field spectra in black, offset for clarity. Vertical dashed lines mark the resonance energies at $B=0$. ({\bf d}) Zeeman splitting of neutral exciton at charge neutrality as well as the hexciton H$_\mathrm{T}$ at $n\approx5.0\times10^{12}$~cm$^{-2}$ and $D\approx0$; solid lines are linear fits yielding the indicated $g$-factors. ({\bf e}) Density-dependent $g$-factor of the H$_\mathrm{T}$ resonance at $D\approx0$. Shaded region indicates the standard deviation. ({\bf f}) Band schematic of the $\sigma^+$-polarized hexciton H$_\mathrm{B}$ at $B>0$: the exciton in the lower conduction band binds two spin-polarized resident electrons, one in each layer, with spin opposite to that of the photoexcited electron. ({\bf g}) Same for the two branches of the hexciton H$_\mathrm{T}$: the $\sigma^+$-polarized H$_\mathrm{T,+}$, in which the spin of the photoexcited electron is antiparallel to that of the resident electrons when $B>0$, and the $\sigma^-$-polarized H$_\mathrm{T,-}$, in which it is parallel.
    \label{fig:fig4}}
\end{figure*}

Importantly, the two investigated multi-body excitonic complexes not only disappear at large $D$, but their nature also changes around $D\approx0$ when the electron density is reduced below $\sim1\times10^{12}\ \mathrm{cm}^{-2}$. This is reminiscent of the disappearance of the hexciton resonance in W-based monolayers at low densities~\cite{VanTuan2022PRL,Li2022,Choi2024}. In both cases, the effect arises from electron localization due to the combined role of strong Coulomb interactions and disorder, which result in the formation of a disorder-pinned electron solid~\cite{VanTuan2023}. In such a case, binding to one electron hinders the ability of an optically excited exciton to bind efficiently to a second electron as long as the localization range of the resident electrons remains smaller than the characteristic length scale of the H$_\mathrm{B}$ or H$_\mathrm{T}$ wave functions~\cite{VanTuan2023}. In this regime, the H$_\mathrm{B}$ transition evolves into a collective excitation of intralayer singlet trions with a photoexcited $V\rightarrow C_\mathrm{B}$ electron-hole pair, while H$_\mathrm{T}$ breaks into two higher-energy components corresponding to collective excitations of both singlet (X$^-_\mathrm{sin}$) and triplet (X$^-_\mathrm{trip}$) intralayer trions with a $V\rightarrow C_\mathrm{T}$ exciton. As directly seen in Fig.~\ref{fig:fig1}{\bf g}, neither of these resonances exhibits a strong energy shift with electron density in this low-density regime, as in W-based monolayers. Concurrently, strong Coulomb repulsion between electrons in the two layers ensures that wherever the bottom (top) layer is occupied by a localized electron, the top (bottom) layer is locally charge-neutral. This, in turn, gives rise to two exciton-like resonances at low densities at $D\approx0$, namely X, arising from a photoexcited electron-hole pair in the same layer as the localized electron, and the undressed X$^0$, excited in the opposite layer. Note that the same effect is also responsible for the presence of two similar resonances at low hole densities around $D\approx0$ (cf. Fig.~\ref{fig:fig1}{\bf g}).

The above interpretation of the character of the optical transitions on the electron-doped side is fully confirmed by our experiments carried out at large magnetic fields. Fig.~\ref{fig:fig4}{\bf a} shows representative evolution of circular-polarization-resolved reflectance spectra with $n$ at $D\approx0$ and $B=4$~T (see Supplemental Material~\cite{SM} for the results at different $B$ fields). The magnetic field induces a sizable spin-down polarization of the itinerant electrons, such that at low densities most of them reside in the $K$ ($K'$) valley in the bottom (top) layer (cf. Fig.~\ref{fig:fig4}{\bf f,g}). In this setting, when $n$ remains below the localization threshold, the X$^-_\mathrm{sin}$ and X$^-_\mathrm{trip}$ resonances become almost fully polarized in opposite circular polarizations, $\sigma^+$ and $\sigma^-$, respectively, fully consistent with their spin-singlet and spin-triplet origins (see also the line cuts in Fig.~\ref{fig:fig4}{\bf c}).

At higher electron densities, when the spectrum becomes dominated by two multi-body excitonic complexes, we observe a striking difference between their selection rules. For H$_\mathrm{B}$, the spin-singlet binding condition requires the photoexcited electron to have opposite spin to that of both resident electrons. As a result, once the latter become fully spin-down-polarized at sufficiently large positive $B$-fields, only a $\sigma^+$ exciton involving the lowest-energy $C_\mathrm{B}$ can form H$_\mathrm{B}$, explaining why H$_\mathrm{B}$ is visible exclusively in this circular polarization (Fig.~\ref{fig:fig4}{\bf b}). 

In contrast to H$_\mathrm{B}$, at $B=0$ the H$_\mathrm{T}$ complex can originate from an exciton binding to electrons of either spin orientation. Consequently, at large $B>0$, the H$_\mathrm{T}$ resonance splits into branches, H$_\mathrm{T,+}$ and H$_\mathrm{T,-}$. In both of them, the exciton binds concurrently to two spin-polarized resident electrons, with the spin of the photoexcited electron antiparallel to that of the resident electrons for $\sigma^+$ excitation and parallel for $\sigma^-$ excitation (see the schematic in Fig.~\ref{fig:fig4}{\bf g}). Importantly, we find that the two branches split nearly symmetrically about the zero-field energy of the H$_\mathrm{T}$ resonance even when the electrons are fully spin-polarized, as shown in Fig.~\ref{fig:fig4}{\bf b} for $n\approx5\times10^{12}\ \mathrm{cm}^{-2}$ (see Supplemental Material~\cite{SM} for other electron densities). This observation indicates that the energy shifts of the H$_\mathrm{T,+}$ and H$_\mathrm{T,-}$ resonances arise almost exclusively from excitonic Zeeman splitting, implying that both complexes have nearly the same binding energy as their zero-field H$_\mathrm{T}$ counterpart. This, in turn, further supports our conclusion that only two resident electrons participate in H$_\mathrm{T}$ formation. Indeed, if all four electrons were involved at $B=0$, spin polarization of the resident electrons by an external $B$-field would reduce the number of electrons available for binding, resulting in a reduction of the binding energy and a concomitant blueshift of the average energy of the two branches. The absence of such a shift supports the identification of H$_\mathrm{T}$ as a hexciton consisting of an exciton bound to a pair of electrons with the same spin orientation, one in each layer.

Alongside being symmetric, the Zeeman splitting between H$_\mathrm{T,+}$ and H$_\mathrm{T,-}$ transitions remains linear with the $B$-field (Fig.~\ref{fig:fig4}{\bf d}), yielding a $g$-factor $g_\mathrm{H_T}\approx-9$ that is only weakly dependent on the electron density (Fig.~\ref{fig:fig4}{\bf e}). Notably, the measured $g$-factors of H$_\mathrm{T}$ and X$^0$ are consistent with the Zeeman shifts of the corresponding energy bands. The calculated band $g$-factors in bMoTe$_2$ are $g_\mathrm{V}\approx4.48$, $g_\mathrm{C_T}\approx-0.04$, and $g_\mathrm{C_B}\approx2.62$ for the valence band and the $C_\mathrm{T}$ and $C_\mathrm{B}$ conduction bands, respectively (Fig.~\ref{fig:bilayer-g} and Appendix~\ref{sec:theory}). The corresponding optical $g$-factors of the $\sigma^\pm$-polarized transitions are therefore $g_\mathrm{H_T}=-2(g_\mathrm{V}-g_\mathrm{C_T})\approx-9.04$ and $g_\mathrm{X^0}=-2(g_\mathrm{V}-g_\mathrm{C_B})\approx-3.72$, in agreement with the measured values for H$_\mathrm{T}$ and X$^0$ (Fig.~\ref{fig:fig4}{\bf d,e}).

In the high $B$-field regime, where the electrons are fully spin-polarized, none of the three hexciton resonances (H$_\mathrm{B}$, H$_\mathrm{T,+}$, and H$_\mathrm{T,-}$) is affected by phase-space filling, as reflected in their similar density-induced redshifts at high $B$-fields (Fig.~\ref{fig:fig4}{\bf a} and Supplemental Material~\cite{SM}). Importantly, the energy splitting between the two $\sigma^+$-polarized hexciton branches, H$_\mathrm{B}$ and H$_\mathrm{T,+}$, is primarily determined by the spin-orbit splitting between the $C_\mathrm{B}$ and $C_\mathrm{T}$ conduction bands. This enables us to provide rough estimate for a spin-orbit splitting of $\Delta_\mathrm{c}\approx6-8$~meV from the splitting at higher $B$-fields. This energy splitting is sizably smaller than the one calculated through density functional theory (DFT); see Appendix Sec.~\ref{sec:theory}. However, we stress that similar discrepancy is also found in WSe$_2$ and WS$_2$ monolayers, wherein the measured splitting is 12--14~meV~\cite{Kapuscinski2021,Ren2023}, while the calculated splitting is about three times larger~\cite{Kormanyos2015}.

All above findings demonstrate that the emergence of multiflavor hexciton transitions in bMoTe$_2$ arises from interlayer hybridization of the electron wavefunctions. This conclusion is further corroborated by our reference resonant reflectance experiments on a different MoTe$_2$ bilayer device, in which the two layers are intentionally twisted relative to each other by an angle $\theta\approx8^\circ$ (see Appendix Sec.~\ref{sec:twist_large_angle}). At such a large $\theta$, the period of the resulting moir\'e potential is less than 3~nm, well below the average carrier spacing even at the highest densities explored in this work. At the same time, the sizable momentum-space separation between the $K$ points of the two constituent monolayers almost completely suppresses interlayer hybridization. As a result, the optical responses measured on the electron- and hole-doped sides are very similar at both high and low displacement fields. In each case, the optical signatures are nearly identical to those observed in the hole-doped natural 2H bMoTe$_2$ bilayer discussed above, as seen in Fig.~\ref{fig:methods_twisted_bilayer}.

Our findings provide evidence for the existence of layer- and valley-coherent optical excitations in a bilayer TMD system hosting an electron system with an otherwise well-defined layer degree of freedom. In contrast to prior monolayer experiments, where multi-body excitonic complexes form by binding to electrons in different spin or valley states, here we demonstrate a qualitatively different mechanism, where layer hybridization of electrons forming photoexcited excitons enables them to concurrently bind to itinerant electrons residing in different layers. Importantly, the sensitivity of the circular polarization of the resulting hexciton resonances to the spin polarization of resident electrons renders hexcitons efficient optical spin sensors in TMD bilayers. More broadly, the hybridization-mediated binding mechanism demonstrated here could be harnessed to generate effective interactions between electrons of different flavors in layered materials, opening a route toward engineering light-mediated interlayer coupling in van der Waals materials.


\paragraph*{Note added.} During the completion of this manuscript, we became aware of a related study of dual-gated bilayer MoTe$_2$~\cite{Ni2026}, focusing on the optical response in the hole-doped regime.

\subsection*{Acknowledgments}
This work was supported by the European Commission through ERC grant OptoQuantTOP (Grant Number 101219354). The views and opinions expressed are those of the authors only and do not necessarily reflect those of the European Union. Neither the European Union nor the granting authorities can be held responsible for them. We also acknowledge support from the Swiss Nanoscience Institute, the Georg H. Endress Foundation, and NCCR Precision, a National Centre of Competence in Research funded by the Swiss National Science Foundation grant 51AU-0\_229299. The authors would like to thank the Swiss National Science Foundation for its financial support. Work at the University of Rochester (theory and interpretation) was supported by the DOE Basic Energy Sciences, Division of Materials Sciences and Engineering, under Award No. DESC0014349. K.W. and T.T. acknowledge support from the JSPS KAKENHI (grant numbers 21H05233 and 23H02052), the CREST (JPMJCR24A5), JST and World Premier International Research Center Initiative (WPI), MEXT, Japan.\\

\subsection*{Author contributions}
T.S. conceived the project. I.K., J.J., and T.S. performed magneto-optical resonant reflectance measurements of the bMoTe$_2$, while X.M. carried out the corresponding PL experiments as well as the reference measurements of the monolayer MoTe$_2$. L.W. fabricated the bMoTe$_2$ device with assistance from J.J. C.J. fabricated and explored the reference twisted MoTe$_2$ bilayer device, with the assistance from T.S. K.W. and T.T. grew the hBN crystals. J.K. and D.-V.T. developed the theoretical model under the guidance of H.D. T.S. and L.W. wrote the manuscript, in consultation with all authors. H.D. and T.S. supervised the project.

\section*{Appendix}

\renewcommand{\thesubsection}{\arabic{subsection}}

\subsection{Device fabrication \label{sec:fabrication}}

The device consists of a natural MoTe$_2$ bilayer encapsulated in hBN, with few-layer graphene flakes serving as the top and bottom gates. A third few-layer graphene flake directly contacts the bMoTe$_2$ and is kept grounded throughout the measurements. MoTe$_2$ (HQ Graphene), hBN (NIMS), and natural graphite (NGS) crystals were mechanically exfoliated onto separate SiO$_2$/Si substrates, and MoTe$_2$ bilayer was identified by its optical contrast. Owing to the air sensitivity of thin MoTe$_2$ flakes, both exfoliation and stacking were performed in a nitrogen-filled glovebox. The flakes were sequentially picked up using a polycarbonate (PC) film supported by a PDMS stamp, and the assembled stack was transferred onto a Si substrate with a 90-nm-thick SiO$_2$ layer and prepatterned Ti/Au electrodes.

The thicknesses of the top and bottom hBN layers, $t_\mathrm{t}\approx29$~nm and $t_\mathrm{b}\approx21$~nm, respectively, were determined from optical contrast calibrated using atomic force microscopy. These thicknesses were chosen to suppress the background reflectance of the device near the bMoTe$_2$ exciton resonance. To this end, we calculated the reflectance of the entire layer stack, including the graphene gates and the SiO$_2$/Si substrate, using the transfer-matrix method and selected hBN flakes with thicknesses close to the calculated optimum. Suppressing the background reflectance in this way enhances the reflectance contrast of the bMoTe$_2$ resonances. The reference devices incorporating a MoTe$_2$ monolayer (Fig.~\ref{fig:methods_linewidth}) and a twisted MoTe$_2$ bilayer (Fig.~\ref{fig:methods_twisted_bilayer}) were fabricated following the same procedure.

\begin{figure}[b!]
	\includegraphics[width=\columnwidth]{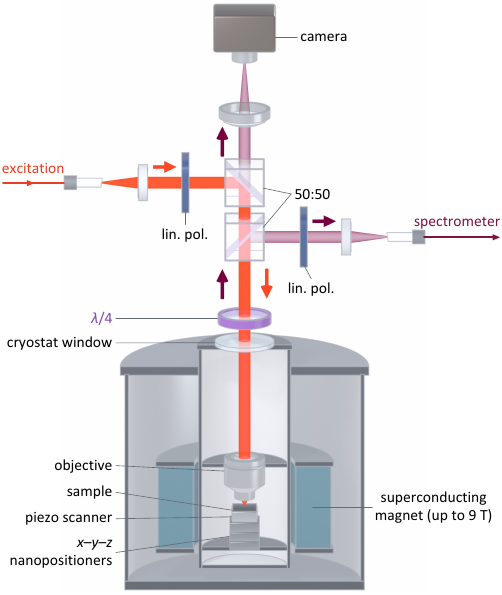}
	\caption{{\bf Experimental setup.} Schematic of the confocal magneto-optical setup used for the reflectance measurements. The polarization of the excitation and detected light is set by the linear polarizers in the two arms together with the common $\lambda/4$ wave plate.}\label{fig:setup}
\end{figure}

\begin{figure*}[]
	\includegraphics{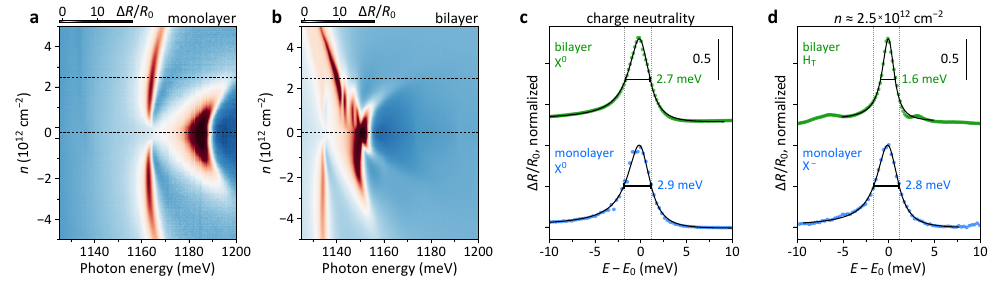}
	\caption{{\bf  Comparison of monolayer and bilayer MoTe$_2$.} ({\bf a},{\bf b}) Carrier-density dependence of $\Delta R/R_0$ for the monolayer (\textbf{a}) and bilayer (\textbf{b}; $D/\epsilon_0\approx0$) devices.
	({\bf c}) Normalized $\Delta R/R_0$ spectra of the exciton resonance X$^0$ at $n=0$ for the monolayer and bilayer, plotted versus $E-E_0$, where $E_0$ is the resonance energy.
	({\bf d}) Same as \textbf{c} for the monolayer X$^-$ and the bilayer H$_\mathrm{T}$ resonance at $n\approx2.5\times10^{12}$~cm$^{-2}$. In (\textbf{c,d}), the vertical scale bar corresponds to 0.5 in normalized $\Delta R/R_0$, and the FWHM of each resonance is indicated. All data were taken at $B=0$, at $T\approx250$~mK (monolayer) and 1.6~K (bilayer).}\label{fig:methods_linewidth}
\end{figure*}

\subsection{Experimental setup \label{sec:experimental_setup}}

Reflectance spectra of the bMoTe$_2$ device were acquired under two different conditions: at $T\approx1.6$~K with a probe power of 80~nW (all main-text reflectance data except Fig.~\ref{fig:fig4}) and at $T\approx3.2$~K with a probe power of 7~nW (Fig.~\ref{fig:fig4}). The PL spectra were also acquired at $T\approx3.2$~K.

The 1.6~K measurements were performed using a confocal microscope setup (Fig.~\ref{fig:setup}) integrated with a cryogen-free magneto-optical cryostat. The sample was mounted on three-axis piezoelectric nanopositioners inside the exchange-gas-filled variable-temperature insert (VTI) of the cryostat. A superconducting coil generated magnetic fields of up to 9~T perpendicular to the sample. Broadband probe light was provided by a superluminescent light-emitting diode (SLED) operating in continuous-wave mode with a spectral bandwidth of $\sim100$~nm centered at 1090~nm. The light was delivered through a single-mode fiber, subsequently transmitted through a wedged optical window into the VTI, and finally focused onto the device to a diffraction-limited spot by an achromatic objective with a numerical aperture of 0.7. To minimize the influence of the probe on the electronic state of the sample, its power, measured in front of the cryostat window, was kept at the nanowatt level specified above. The reflected light was collected by the same objective, separated from the incident beam by a beam splitter, and coupled into a second single-mode fiber connected to a spectrometer equipped with a liquid-nitrogen-cooled InGaAs camera. Combinations of linear polarizers and achromatic wave plates in the excitation and collection arms enabled independent control of the excitation and detection polarizations, allowing the $\sigma^+$ and $\sigma^-$ components to be detected separately.

The 3.2~K dataset, including all PL spectra, was acquired using a similar setup. For PL measurements, the sample was excited with a continuous-wave 980-nm laser at a power of 9.5~$\mu$W. To suppress residual laser light in the detected signal, a 1000-nm short-pass filter and a 1050-nm long-pass filter were placed in the excitation and collection arms, respectively.


\subsection{Calibration of the carrier density and displacement field\label{sec:n_D_calibration}}

As mentioned in the main text, the device is controlled electrostatically by applying voltages $V_\mathrm{TG}$ and $V_\mathrm{BG}$ to the top and bottom gates, respectively, while keeping the bMoTe$_2$ grounded. Within the parallel-plate capacitor model, this dual-gated architecture enables independent control of the chemical potential and the displacement field through the following combinations of the applied voltages, $V_\mu=(V_\mathrm{BG}+V_\mathrm{TG}\,t_\mathrm{b}/t_\mathrm{t})/2$ and $D/\epsilon_0=\epsilon_\mathrm{hBN}(V_\mathrm{BG}/t_\mathrm{b}-V_\mathrm{TG}/t_\mathrm{t})/2$, respectively, where $t_\mathrm{t}$ ($t_\mathrm{b}$) denotes the thickness of the top (bottom) hBN spacer and $\epsilon_\mathrm{hBN}\approx3.1$ is the dielectric constant of hBN~\cite{Popert2022}. The ratio $t_\mathrm{b}/t_\mathrm{t}$ can be estimated directly from a reflectance contrast map acquired as a function of $V_\mathrm{TG}$ and $V_\mathrm{BG}$. We chose this ratio such that, upon conversion to $V_\mu$ and $D$, the charge-neutral region, which appears as a bright band in the spectrally averaged reflectance contrast, extends along a line of constant $V_\mu$ and the map is symmetric about $D=0$ (Fig.~\ref{fig:fig1}{\bf b}). This procedure yields $t_\mathrm{b}/t_\mathrm{t}\approx0.72$, which we used to parametrize the gate voltages in all measurements. This value is in good agreement with the independently determined hBN spacer thicknesses of $t_\mathrm{t}\approx29$~nm and $t_\mathrm{b}\approx21$~nm obtained from optical contrast (Appendix Sec.~\ref{sec:fabrication}).

The carrier density is then given by $n=2\epsilon_0\epsilon_\mathrm{hBN}(V_\mu-V_\mu^{0})/(e\,t_\mathrm{b})$, corresponding to $1.6\times10^{12}$~cm$^{-2}$ per volt of $V_\mu$. Here, $V_\mu^{0}$ denotes the threshold voltage for electron or hole doping on the respective side of the charge-neutral region around $V_\mu=0$. For each value of $D$, we determined these threshold voltages from the onset of the corresponding X$^\pm$ resonance in the zero-field dataset and used the same $V_\mu^{0}$ values at all magnetic fields. The monolayer reference device (Appendix Sec.~\ref{sec:mono_bi_cmp}), featuring the same dual-gated geometry (Appendix Sec.~\ref{sec:fabrication}), was calibrated using the same procedure, with $t_\mathrm{b}/t_\mathrm{t}\approx0.93$ and $t_\mathrm{t}\approx22$~nm. The same approach was also applied to the twisted-bilayer device (Appendix Sec.~\ref{sec:twist_large_angle}), with $t_\mathrm{b}/t_\mathrm{t}\approx1$ and $t_\mathrm{t}\approx28$~nm.

\begin{figure*}[]
	\includegraphics{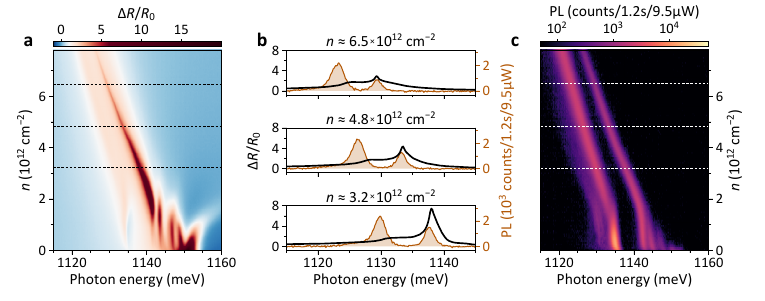}
	\caption{{\bf Comparison of reflectance contrast and PL.} ({\bf a}) Carrier-density dependence of $\Delta R/R_0$ at $D/\epsilon_0\approx0$ and $B=0$.
	({\bf b}) $\Delta R/R_0$ and PL spectra at the three electron densities indicated by dashed lines in \textbf{a} and \textbf{c}.
	({\bf c}) Same as \textbf{a} for PL (logarithmic color scale). Reflectance and PL were measured at $T\approx1.6$~K and $T\approx3.2$~K, respectively.}\label{fig:methods_rc_pl}
\end{figure*}


\subsection{Analysis of optical spectra\label{sec:spectra_analysis}}

Reflectance contrast spectra were acquired using broadband probe light (Appendix Sec.~\ref{sec:experimental_setup}). At each magnetic field, the recorded counts $R$ were normalized to a background spectrum $R_0$ measured at the same field and in the same polarization on a spot of the device away from the bMoTe$_2$ flake, such that $\Delta R/R_0=(R-R_0)/R_0$.

The energies, linewidths, and spectral weights of the optical resonances were extracted by fitting each resonance individually with a single dispersive Lorentzian profile, $\mathcal{L}(E)=A\,[(\gamma/2)\cos\varphi+(E-E_0)\sin\varphi]/[(\gamma/2)^2+(E-E_0)^2]$, within a spectral window around it, superimposed on a smooth background described by a polynomial of at most second order in energy. Here, $E_0$, $\gamma$, $\varphi$, and $A$ denote the resonance energy, full-width-at-half-maximum (FWHM) linewidth, phase, and spectral weight, respectively. 

\subsection{Comparison with monolayer MoTe$_2$\label{sec:mono_bi_cmp}}

To further support that bMoTe$_2$ hosts a direct bandgap at the $K$ and $K'$ points, we compared its optical response with that of a MoTe$_2$ monolayer reference device. As shown in Fig.~\ref{fig:methods_linewidth}{\bf a}, the reflectance spectra of the monolayer closely resemble each other in the electron- and hole-doped regimes, similar to bMoTe$_2$ in the layer-polarized regime (Fig.~\ref{fig:fig1}{\bf e}).

If the band extrema of bMoTe$_2$ were located away from the $K$ and $K'$ points, the bright $K$-valley excitons could relax into lower-lying momentum-indirect states via phonon-assisted scattering. This additional decay channel would broaden the bilayer resonances relative to their monolayer counterparts. In contrast, no such broadening was found in our measurements. At charge neutrality, the exciton resonance X$^0$ of bMoTe$_2$ at $D/\epsilon_0\approx0$ exhibits a FWHM linewidth of 2.7~meV, comparable to the 2.9~meV measured for the monolayer despite slightly higher measurement temperature of the bilayer (Fig.~\ref{fig:methods_linewidth}{\bf c}). The same holds in the presence of itinerant electrons: at $n\approx2.5\times10^{12}$~cm$^{-2}$, the H$_\mathrm{T}$ resonance of the bilayer (1.6~meV) is even narrower than X$^-$ of the monolayer (2.8~meV; Fig.~\ref{fig:methods_linewidth}{\bf d}).

\subsection{Comparison of reflectance contrast and PL\label{sec:RC_PL_cmp}}

Further evidence for the direct bandgap of bMoTe$_2$ comes from a comparison between the reflectance contrast and PL spectra measured as a function of carrier density at $D/\epsilon_0\approx0$ (Fig.~\ref{fig:methods_rc_pl}). In an indirect-bandgap semiconductor, photoexcited carriers relax toward the lower-lying indirect band extrema, such that one expects phonon-assisted emission at energies below the direct optical resonances observed in reflectance. In bMoTe$_2$, by contrast, the PL spectra in the electron-doped regime exhibit the same resonances as the reflectance contrast spectra (Fig.~\ref{fig:methods_rc_pl}{\bf a},{\bf c}). This is further illustrated by the spectra at three electron densities shown in Fig.~\ref{fig:methods_rc_pl}{\bf b}, where both the H$_\mathrm{B}$ and H$_\mathrm{T}$ resonances exhibit negligible Stokes shifts~\cite{Cadiz2017,Tran2017}. Moreover, no additional emission is observed at lower energies. Together, these observations strongly suggest that the lowest-energy optical excitations in bMoTe$_2$ are the bright transitions at the $K$ and $K'$ points probed in reflectance, consistent with a direct bandgap.\\

\begin{figure*}[]
	\includegraphics{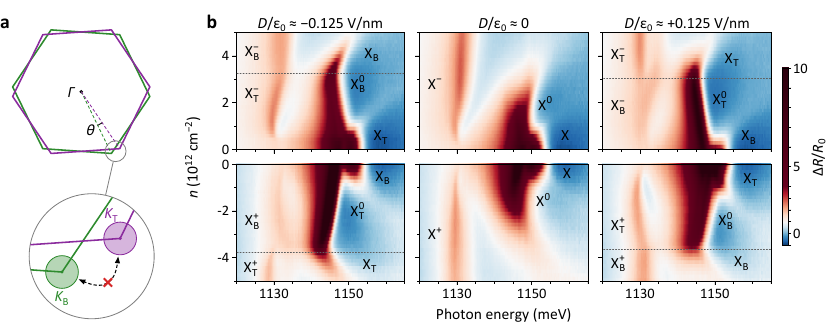}
	\caption{{\bf Optical response of a large-angle twisted MoTe$_2$ bilayer.} ({\bf a}) Schematic of the Brillouin zones of the top (purple) and bottom (green) MoTe$_2$ layers, in a twisted geometry rotated by $\theta\approx8^\circ$. The magnified view illustrates that the $K$ points of the two layers, and hence the corresponding Fermi seas (shaded), are displaced in momentum space, quenching interlayer hybridization. ({\bf b}) Carrier-density dependence of $\Delta R/R_0$ at the indicated displacement fields, measured at $B=0.2$~T and $T\approx4$~K. Dotted lines mark the onset of doping of the second layer. Resonances are labeled following the notation of the main text.\label{fig:methods_twisted_bilayer}}
\end{figure*}

\begin{figure*}[]
\includegraphics[width=0.7\textwidth]{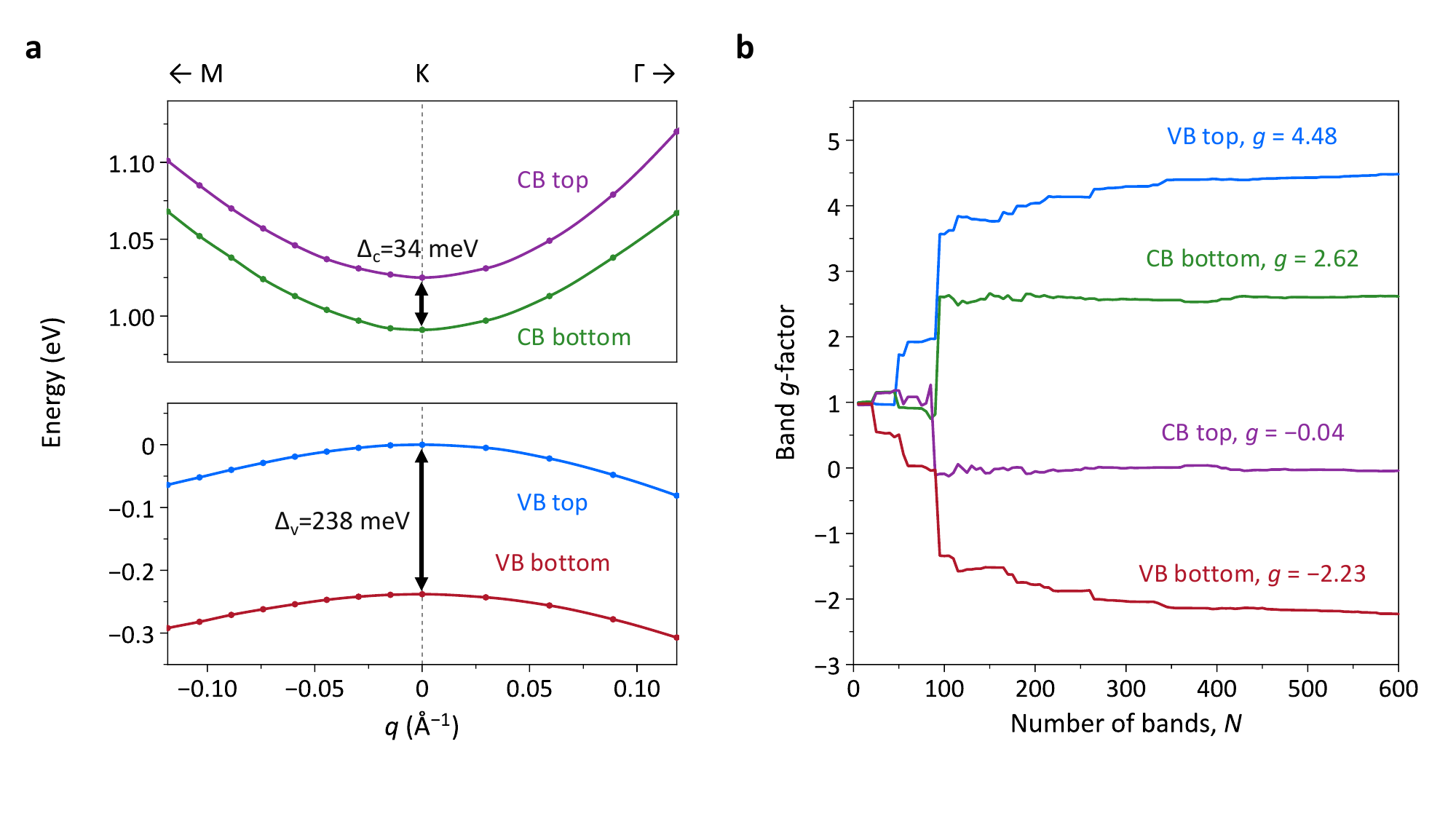}
\caption{\textbf{Calculated energy bands and their \boldmath$g$\unboldmath-factors in bilayer MoTe$_2$.}
(\textbf{a}) Energy dispersion along the $K$--$M$ and $K$--$\Gamma$ directions of the top and bottom valleys in the conduction band  (CB, upper panel) and valence band (VB, lower panel). Energies are taken relative to the topmost valence band at $K$. Each energy band is spin degenerate due to inversion and time reversal symmetries. The arrows indicate the energy splittings in the CB and VB at $K$ ($\Delta_{\mathrm{c}}$ and $\Delta_{\mathrm{v}}$).
(\textbf{b})  $g$-factors of the spin-up energy bands at $K$ as a function of the number of energy bands retained in the orbital contribution ($N$ in Eq.~(\ref{eq:L})).
Colors identify the same bands in both panels. $g$-factors of the spin-down energy bands have opposite signs.}
\label{fig:bilayer-g}
\end{figure*}


\subsection{Reference measurements on a large-angle twisted MoTe$_2$ bilayer\label{sec:twist_large_angle}}

To establish how the optical response of a MoTe$_2$ bilayer evolves with electron doping in the absence of interlayer hybridization, we studied a reference device based on a large-angle twisted MoTe$_2$ bilayer (tMoTe$_2$). The device was fabricated as described in Appendix Sec.~\ref{sec:fabrication}, except that the bilayer was formed by cutting a single MoTe$_2$ monolayer into two pieces and stacking them with a relative rotation. From optical microscope images of the stacked flakes, we estimate a twist angle of $\theta\approx8^\circ$. In such a twisted bilayer, the $K$ points of the two layers are displaced in momentum space, which suppresses interlayer tunneling of the conduction-band electrons. Fig.~\ref{fig:methods_twisted_bilayer} shows the carrier-density dependence of the reflectance contrast of tMoTe$_2$ at three displacement fields, measured at $T\approx4$~K and $B\approx0$~T with a probe power of 30~nW. In contrast to bMoTe$_2$, the spectra of tMoTe$_2$ evolve nearly identically on the electron- and hole-doped sides, both at finite $D$ and at $D/\epsilon_0=0$. On both sides, they follow the same pattern as the hole-doped regime of bMoTe$_2$ (Figs.~\ref{fig:fig1}{\bf e}--{\bf g}): the exciton in each layer is dressed only by carriers residing in the same layer, giving rise to intralayer X$^\pm$ and X resonances, while the exciton in the other layer exhibiting redshift. In particular, no counterparts of the H$_\mathrm{B}$ and H$_\mathrm{T}$ resonances appear on the electron side, even at $D/\epsilon_0=0$. This shows that in tMoTe$_2$ the electrons, like the holes, remain confined to individual layers, and that the H$_\mathrm{B}$ and H$_\mathrm{T}$ resonances observed in bMoTe$_2$ are not a generic feature of electron-doped MoTe$_2$ bilayers but originate from the interlayer hybridization of the conduction bands in the natural bilayer.

\subsection{Theoretical simulations of electronic structure and band \boldmath$g$-factors\label{sec:theory}}

We performed density functional theory (DFT) calculations for 2H-stacked bilayer MoTe$_2$ using Quantum ESPRESSO.
The calculations included spin--orbit coupling in a noncollinear framework with fully relativistic ultrasoft pseudopotentials.
The plane-wave cutoffs for the spinors and charge density were 80 and 800~Ry, respectively.
For the $g$-factors, we converged the charge density on a $\Gamma$-centered $15\times15\times1$ mesh, then computed 600 states ($N=600$) at~$K$.

At zero field, each energy band $n$ at $K$ has two degenerate spin partners.
We use $s=+1$ for spin up and $s=-1$ for spin down.
In out-of-plane magnetic field $B$, the linear Zeeman shift is
\begin{equation}
  \delta E_{n,s}=s\,g_{n,\uparrow}(K)\,\mu_B B ,
\end{equation}
where $\mu_B$ is the Bohr magneton and $g_{n,\uparrow}(K)$ is the signed spin-up value in Fig.~\ref{fig:bilayer-g}\textbf{b}.
The two spin partners have opposite $g$-factors.
Inversion symmetry gives the same $g$-factor at $K$ and $K'$ for a fixed spin.

\noindent
The single-particle $g$-factor is written by
\begin{equation}
  g_{n\mathbf{k}} = L_{n\mathbf{k}} + \Sigma_{n\mathbf{k}} .
\end{equation}

The orbital contribution $L_{n\mathbf{k}}$ is calculated from sum of momentum matrix elements $p^\alpha_{nm\mathbf{k}} = \langle n\mathbf{k}|p_\alpha|m\mathbf{k}\rangle , \alpha=(x,y)$,
\begin{equation}
  L_{n\mathbf{k}} =
  \frac{1}{i m_0}\sum_{m\neq n}^{N}\,
  \frac{p^x_{nm\mathbf{k}}\,p^y_{mn\mathbf{k}}
       -p^y_{nm\mathbf{k}}\,p^x_{mn\mathbf{k}}}
       {\epsilon_{n\mathbf{k}}-\epsilon_{m\mathbf{k}}} . \label{eq:L}
\end{equation}
Here $n$ and $m$ label individual states. $m_0$ is the free-electron mass and $\epsilon_{n\mathbf{k}}$ is the eigenvalue.
The sum runs over the $N$ states and excludes those degenerate with $n$.

We obtained the spin contribution from the difference between the spin-up and spin-down weights,
\begin{equation}
  \Sigma_{n\mathbf{k}} = \langle n\mathbf{k}|\sigma_z|n\mathbf{k}\rangle .
\end{equation}

\clearpage
\onecolumngrid
\pagestyle{empty}

\newcounter{SMpage}
\setcounter{SMpage}{0}

\AddToHook{shipout/background}{%
    \stepcounter{SMpage}%
    \ifnum\value{SMpage}<3
        \put(0,-\paperheight){%
            \includegraphics[
                page=\arabic{SMpage},
                width=\paperwidth
            ]{SM.pdf}%
        }%
    \fi
}

\null
\clearpage
\null
\clearpage

\end{document}